\documentclass[conference]{IEEEtran}
\usepackage{algorithm}
\usepackage{algorithmic}
\IEEEoverridecommandlockouts
\usepackage{cite}
\usepackage{amsmath,amssymb,amsfonts}
\usepackage{amsthm}
\usepackage{graphicx}
\usepackage{textcomp}
\usepackage{xcolor}
\usepackage[export]{adjustbox}
\usepackage{subfig}
\usepackage{float}
\usepackage{enumerate}
\usepackage{multirow}
\usepackage{hyperref}
\newtheorem{theorem}{Theorem}

\def\BibTeX{{\rm B\kern-.05em{\sc i\kern-.025em b}\kern-.08em
    T\kern-.1667em\lower.7ex\hbox{E}\kern-.125emX}}
\begin{document}

\title{uDDS: Universal Distributed Data Sealing for TEE\\
}

\author{\IEEEauthorblockN{Ivan Tsz Fung Wong}
\IEEEauthorblockA{\textit{Independent Researcher} \\
Hong Kong \\
paper@ivan.bz}
\and
\IEEEauthorblockN{Sam Ng\textsuperscript{*}}
\IEEEauthorblockA{\textit{Independent Researcher} \\
Hong Kong \\
samngms@gmail.com}
\and
\IEEEauthorblockN{Jason Lau}
\IEEEauthorblockA{\textit{Independent Researcher} \\
Hong Kong \\
Jason@ZeroClicks.ai}
}

\maketitle
\begingroup
\renewcommand{\thefootnote}{}
\footnotetext{\textcopyright~2026 IEEE. Personal use of this material is permitted. Permission from IEEE must be obtained for all other uses, in any current or future media, including reprinting/republishing this material for advertising or promotional purposes, creating new collective works, for resale or redistribution to servers or lists, or reuse of any copyrighted component of this work in other works.}
\endgroup

\begin{abstract}
    Trusted Execution Environments (TEEs) provide hardware-rooted confidentiality, yet their native sealing mechanisms remain platform-specific—each platform requires distinct APIs, libraries, and trust assumptions. Intel SGX binds sealed data to individual CPUs, AWS Nitro Enclaves require trusting AWS KMS, and developers must write separate sealing logic for each platform. We present uDDS, a \textbf{Universal Distributed Data Sealing} framework that provides a single, unified sealing interface across heterogeneous TEEs while preserving data confidentiality even from the sealing service operator. uDDS uses \textbf{blind decryption}: clients blind their ciphertext before submission, enabling uDDS to decrypt under its private key without learning the plaintext. A \textbf{Raft-based consensus layer} replicates cryptographic secrets exclusively in TEE memory, achieving crash fault tolerance and rollback resistance without persistent storage. uDDS provides \textbf{distributed monotonic counters} for replay protection and \textbf{cryptographic audit logs} for operator accountability. Our 9-node AWS Nitro Enclave deployment across 5 regions achieves 315ms unsealing latency with full attestation and audit logging, 7.9-second cluster initialization, and tolerates complete failure of any 2 regions, demonstrating that vendor-agnostic TEE sealing with strong security guarantees is practical for production workloads.
\end{abstract}


\section{Introduction}

Confidential computing workloads face a critical interoperability barrier: \textbf{each TEE platform requires distinct sealing code, APIs, and trust models}. Intel SGX binds sealed data to individual CPUs via MRENCLAVE/MRSIGNER policies \cite{sgx_explained}, requiring developers to use SGX-specific SDK functions and handle CPU-bound key derivation. AWS Nitro Enclaves delegates sealing to AWS KMS \cite{aws_nitro_enclave}, introducing a third-party trust dependency unsuitable for zero-trust deployments. ARM TrustZone \cite{trustzone_explained} and Intel TDX \cite{cheng2024intel_tdx} expose entirely different sealing primitives. Consequently, organizations deploying confidential workloads across heterogeneous TEEs (e.g., SGX on-premise, Nitro in AWS, TrustZone at edge) must maintain separate codebases with platform-specific sealing logic, multiplying engineering effort and fragmenting security postures.

This fragmentation hinders two critical use cases. \textit{Disaster recovery} requires geo-distributed secret replication, yet developers must implement separate replication logic for each platform's native sealing mechanism. \textit{Multi-cloud deployments} demand unified interfaces—a confidential database using uDDS sealing can run identically on SGX, Azure Confidential VMs, or AWS Nitro with the same library, whereas native sealing requires developers to master platform-specific sealing mechanisms for each target platform.

We present \textbf{uDDS} (Universal Distributed Data Sealing), the first system that supports sealing and unsealing across multiple TEE platforms while maintaining confidentiality even from the sealing service operator. uDDS makes four contributions:

\begin{enumerate}
    \item \textbf{Blind decryption for operator-oblivious unsealing}: Clients blind their ciphertext with a random factor before submission; uDDS decrypts the blinded value without learning plaintext or original ciphertext \cite{blind_decryption}. This enables third-party sealing services where operators cannot access sealed data.
    
    \item \textbf{Volatile-only secret replication}: A Raft-based consensus layer \cite{raft_consensus} replicates the master secret across TEE memory without persistent storage, achieving crash fault tolerance (CFT) and rollback resistance. TEE hardware isolation justifies crash fault tolerance (CFT) over Byzantine fault tolerance (BFT), reducing protocol complexity.
    
    \item \textbf{Universal TEE interface}: A single sealing API works identically across SGX, TrustZone, and Nitro—developers write sealing code once and deploy to any platform without modification. Deterministic key derivation from attestation attributes (MRSIGNER, product ID) ensures consistent behavior. Distributed monotonic counters replicated via consensus provide replay protection without hardware dependencies.
    
    \item \textbf{Empirical validation}: Our 9-node AWS Nitro Enclave deployment across 5 regions achieves 315ms unsealing latency, demonstrating practical feasibility with geographic fault tolerance. 
\end{enumerate}

\section{Related Work}

Data sealing is a critical aspect of TEE functionality, enabling sensitive data to persist securely beyond the trusted environment. This section examines existing approaches and their limitations. Recent surveys provide comprehensive overviews of secure computation using TEEs \cite{li2023tee_survey,harinath2017security} and highlight the ongoing challenges in this rapidly evolving field.

\begin{table*}[ht]
\centering
\caption{Feature Comparison of uDDS and Related Sealing Solutions. \textit{[Prototype]} indicates implemented and evaluated; \textit{[Design]} indicates design-level support requiring platform-specific implementation. uDDS prototype currently targets Nitro Enclaves; SGX and TrustZone implementations are future work.}
\label{tab:comparison}
\begin{tabular}{|l|p{2.8cm}|p{2.5cm}|p{2.2cm}|p{4.5cm}|}
\hline
\textbf{Solution} & \textbf{Platforms Supported} & \textbf{Fault Tolerance} & \textbf{Monotonic Counters} & \textbf{Threat Coverage} \\ 
\hline\hline
\textbf{uDDS} & Nitro [Prototype], SGX [Design], TrustZone [Design] & Raft-based CFT & Yes (distributed) & Blind decryption, rollback/replay protection, audit logging \\ 
\hline
Intel SGX Sealing & Intel SGX only & None (CPU-bound) & Yes (hardware) & Single-CPU confidentiality, platform-specific API \\ 
\hline
AWS Nitro KMS & Nitro Enclaves only & AWS KMS HA & No & KMS-based sealing, requires cloud provider trust \\ 
\hline
MarbleRun & Intel SGX only\footnotemark & Pod-level recovery & No & SGX orchestration, single-platform \\ 
\hline
Loose SEAL & TDX (via SGX proxy) & SGX sidecar tolerance & Via SGX proxy & TDX-to-SGX proxy, limited cross-platform \\ 
\hline
\end{tabular}
\footnotetext{MarbleRun recently added limited TDX support via SGX interoperability; however, it remains primarily Intel-specific and does not support AWS Nitro Enclaves or ARM TrustZone.}
\end{table*}

\subsection{Platform-Specific Sealing Mechanisms}

TEE platforms typically provide native sealing capabilities with platform-specific implementations. Intel SGX offers sealing through specialized instructions using either MRENCLAVE (enclave identity-bound) or MRSIGNER (signer-bound) policies \cite{sgx_explained}. While effective for single-machine deployments, SGX sealing faces significant limitations in distributed environments as sealed data is bound to the specific CPU that performed the sealing operation, complicating software development for applications requiring data backup and recovery across different physical machines.

AMD SEV (Secure Encrypted Virtualization) implements VM-level protection with its key management based on a hardware security processor, binding secrets to the platform rather than allowing cross-platform migration \cite{b4}. Recent developments in AMD SEV-SNP further strengthen VM isolation with integrity protection \cite{amd_sev_snp}. Similarly, Intel TDX (Trust Domain Extensions) provides VM protection but lacks comprehensive native data sealing capabilities, creating gaps in persistent data protection \cite{cheng2024intel_tdx}.

ARM TrustZone provides another approach to platform-specific sealing through its secure world isolation. Research has demonstrated various applications of ARM TrustZone for building trusted runtime environments \cite{santos2014trustzone} and user-space enclaves \cite{brasser2019sanctuary}, each with their own sealing mechanisms and associated limitations in cross-platform scenarios.

\subsection{Cloud Provider TEE Solutions}

Cloud providers have developed proprietary approaches to TEE data management. AWS Nitro Enclaves represents a prominent example, offering isolated compute environments without persistent storage. For data sealing, Nitro Enclaves relies on AWS Key Management Service (KMS) through a specialized cryptographic attestation process \cite{aws_nitro_security}. Although functional, this approach introduces fundamental security concerns for highly sensitive workloads, as it requires trusting the cloud provider's key management infrastructure to not access sealed plaintext.

Google Cloud Confidential Computing and Azure Confidential Computing similarly offer TEE capabilities with platform-specific data protection mechanisms, but each implements different approaches to data sealing, creating significant interoperability challenges for multi-cloud deployments \cite{russinovich2021confidential}.

\subsection{TEE Orchestration and Management Systems}

MarbleRun \cite{marblerun} from Edgeless Systems addresses TEE management challenges in containerized environments by providing a control plane for confidential computing applications \cite{marblerun}. Operating as a specialized pod in Kubernetes, MarbleRun handles attestation and key management for SGX-based microservices. While it allows applications to be recreated on different CPUs without manual key management concerns, MarbleRun primarily focuses on SGX environments and lacks the cross-platform compatibility required for diverse TEE deployments.

\subsection{Proxy-Based Sealing Solutions}

Loose SEAL represents an innovative approach to address gaps in TDX native sealing capabilities by utilizing SGX sealing provider sidecars \cite{loose_seal}. This approach enables crash-tolerant TDX applications by delegating sealing operations to an SGX-compatible component. While conceptually similar to aspects of uDDS, Loose SEAL functions more as a proxy for specific TEE platforms rather than providing a universal solution that works natively across diverse TEE implementations.

Commercial solutions such as Anjuna Seaglass also aim to provide universal confidential computing platforms \cite{anjuna_seaglass}. However, these solutions typically focus on application deployment and runtime management rather than addressing the fundamental data sealing interoperability challenges that uDDS targets.

\subsection{Limitations of Current Approaches}

Existing TEE data sealing solutions suffer from several critical limitations:

\begin{enumerate}
    \item \textit{Platform Dependency}: Most solutions are tightly coupled to specific TEE implementations, creating silos in confidential computing deployments \cite{mofrad2018sgx_amd_comparison}.
    \item \textit{Platform Fragmentation}: Developers must learn platform-specific data sealing mechanisms for each TEE platform, multiplying engineering effort and preventing code reuse across SGX, Nitro, and TrustZone deployments.
    \item \textit{Solution Immaturity}: Without a unified solution, developers are forced to implement custom sealing mechanisms that need to be reviewed and audited separately, and may not be as secure, reliable, or performant as a well-audited standardized solution.
\end{enumerate}

These limitations highlight the need for a universal data sealing solution that provides a single, consistent API across different TEE implementations, eliminates platform-specific code duplication, and maintains strong security guarantees without requiring trust in third-party services—challenges that uDDS addresses through its blind decryption mechanism and unified interface.

\section{uDDS System Design}

\begin{figure*}[t]
    \centering
    \includegraphics[width=0.7\textwidth]{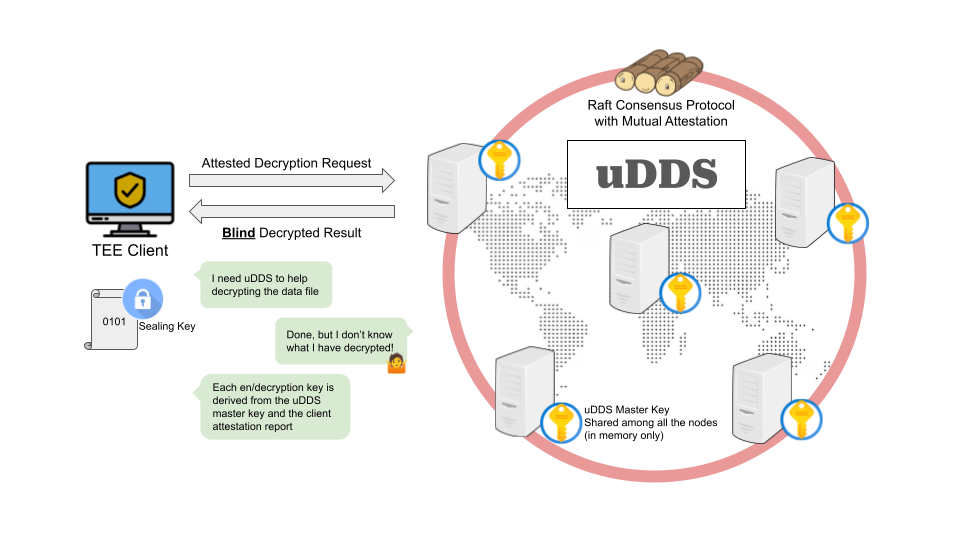}
    \caption{uDDS System Overview}
    \label{fig:udds_overview}
\end{figure*}

Refer to Fig. \ref{fig:udds_overview}, the Universal Distributed Data Sealing (uDDS) system provides a single, unified sealing API that works identically across SGX, TrustZone, and Nitro platforms. By abstracting platform-specific sealing mechanisms through blind decryption and deterministic key derivation, uDDS eliminates the need for developers to write separate sealing code for each TEE. This section details the core design principles of uDDS, including its cluster organization, data management strategy, and consensus mechanism.

\subsection{Rationale for Distributed Consensus}

Hardware isolation prevents unauthorized code modification in typical threat scenarios, allowing crash fault tolerance (CFT) rather than Byzantine fault tolerance (BFT), significantly reducing protocol complexity. However, uDDS security against sophisticated adversaries—including recent side-channel attacks (e.g., Foreshadow, Plundervolt) and physical attacks on TEE hardware—relies primarily on the blind decryption property: even if compromised nodes behave arbitrarily, they observe only mathematically useless blinded ciphertext. For high-assurance deployments requiring Byzantine resilience against node compromise, a Byzantine fault-tolerant consensus layer (e.g., PBFT, HotStuff) can replace Raft with minimal changes to the uDDS API.

\subsection{System Overview}

The uDDS infrastructure consists of a distributed cluster of nodes, each operating within an AWS Nitro Enclave environment to provide hardware-based security guarantees. The cluster follows several key design principles:

\begin{enumerate}
    \item \textit{Distributed Redundancy}: The cluster comprises at least three nodes, with the total node count maintained as an odd number to facilitate consensus decisions. For a 9-node deployment across independent AWS regions, the mean-time-between-failure (MTBF) is approximately 2.5 billion years, ensuring exceptional resilience against regional outages (see Appendix \ref{app:raft-availability}).
    \item \textit{TEE Isolation}: Each node operates within a trusted execution environment, providing hardware-based isolation for sensitive operations.
    \item \textit{Mutual Attestation}: Nodes undergo rigorous mutual attestation when joining the cluster or committing any action, ensuring that only properly verified TEEs can participate in the system.
    \item \textit{No Persistent Storage Dependency}: The architecture does not itself rely on any data sealing mechanism. This design choice enables uDDS to store the master secret exclusively in volatile TEE memory.
\end{enumerate}

\subsection{Data Organization}
\label{sec:data_organization}

The uDDS cluster securely manages critical data in the application state machine, with all data maintained exclusively in TEE-protected memory to ensure security and prevent external manipulation.

The application state machine maintains the core uDDS functionality and stores the following data exclusively in memory within the TEE-protected nodes:

\begin{enumerate}
    \item \textit{Master Secret}: The intra-cluster AES \cite{aes_standard} encryption key and the Secure Blind Decryption (SBD) private key are deterministically derived from a single master secret. At startup, a node either (i) generates a fresh master secret or (ii) securely retrieves it from a peer following successful remote attestation. This exchange occurs \emph{prior} to the node joining the Raft cluster; thereafter, every consensus message is protected by keys derived from this master secret.

    \item \textit{Client Version Registry}: Contemporary TEEs (e.g., Intel SGX and ARM TrustZone) embed a Security Version Number (ISVSVN) in their attestation reports. uDDS maintains an in-memory registry that records, for each client identity, the maximal ISVSVN observed. \textbf{Client identities are indexed by $H = \text{HKDF}(\text{MRSIGNER} \| \text{product\_id} \| \text{master\_secret})$, ensuring deterministic lookup across cluster nodes while binding registry entries to the current master secret.} For AWS Nitro Enclaves, application-specific version information included in the attestation document serves as the equivalent versioning mechanism. The blind decryption is then released only if the client version is at least as recent as that of the sealing enclave, thereby precluding downgrade attacks. The registry is updated through consensus whenever a client with a newer version is attested.
    
    \item \textit{Monotonic Counters}: Modern firmware exposes replay-protected monotonic counters (RPMC) \cite{advanced_monotonic_counter,rollback_detection} that advance irreversibly across reboots. uDDS virtualises this abstraction by replicating a set of logical counters through Raft. \textbf{Each counter is identified by the tuple $(H, \text{counter\_name})$ where $H = \text{HKDF}(\text{MRSIGNER} \| \text{product\_id} \| \text{master\_secret})$, associating counters with specific client binaries.} An enclave can, for instance, embed such a counter in a signed configuration file and reliably detect rollbacks if an adversary replays an older version. Consensus replication ensures both consistency and high availability of counter values.
    
    \item \textit{Audit Log Cache}: The state machine maintains an Least Recently Used (LRU) cache of audit events that tracks cluster membership changes and critical operations. The cache stores the most recent 10,000 entries, offering transparency on nodes' important events such as join and leave activities to authorized uDDS server nodes.
\end{enumerate}

The Raft consensus protocol maintains standard fields (current term, voted-for, log entries, commit index, last applied index, next index, match index, etc.) exclusively within TEE-protected memory with no persistence to disk. Since nodes can only join the Raft cluster after successful attestation and master secret distribution, version verification is inherently ensured through the attestation process, eliminating the need for additional consensus-layer version tracking.

\section{Secure Blind Decryption Protocol}

\begin{figure*}[t]
    \centering
    \subfloat[\centering SBD Protocol]{{\includegraphics[width=6cm,valign=t]{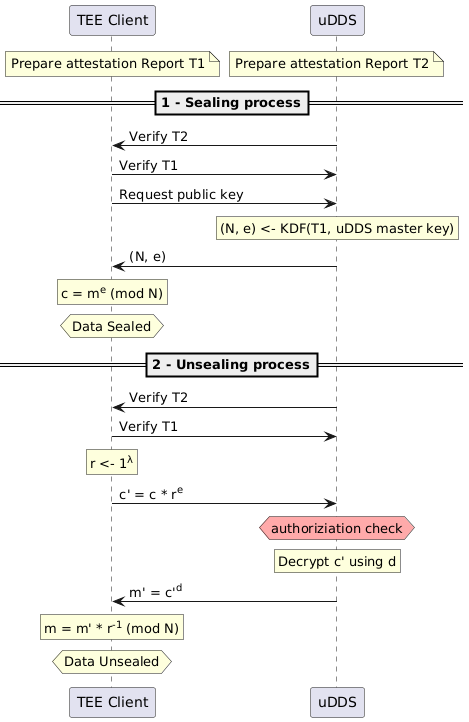} }}%
    \qquad
    \qquad
    \subfloat[\centering Counter Protocol]{{\includegraphics[width=6cm,valign=t]{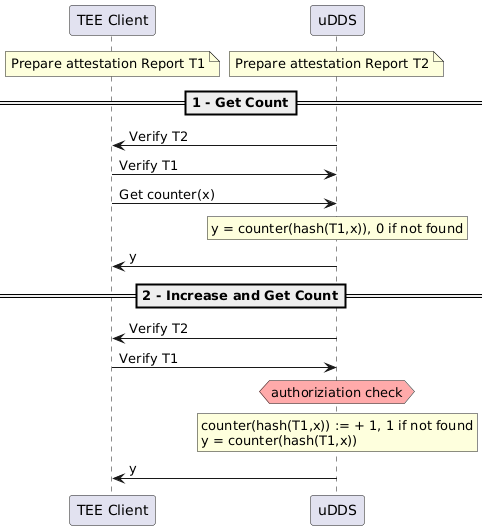} }}%
    \caption{uDDS SBD Protocols}%
    \label{fig:udds_protocols}%
\end{figure*}

Secure Blind Decryption (SBD) forms the cryptographic foundation of uDDS, enabling the system to perform decryption operations on behalf of client TEEs without ever learning the plaintext content. This section details how uDDS adapts established blind decryption techniques \cite{blind_signatures,blind_decryption} within a distributed TEE environment.

The SBD protocol addresses a fundamental challenge: uDDS must decrypt client data to fulfill unsealing requests, yet should never gain access to the actual plaintext. This property enables third-party operation scenarios where clients cannot fully trust the sealing service operator.

\subsection{Cryptographic Foundations}

The uDDS blind decryption protocol builds upon Chaum's foundational blind signature scheme \cite{blind_signatures} and its adaptation to RSA-based blind decryption \cite{blind_decryption}. These techniques have been extensively analyzed with formal security proofs demonstrating semantic security under standard cryptographic assumptions. Rather than re-proving these foundational results, we focus on demonstrating correctness of our implementation and adaptation to the distributed TEE context.

\subsection{Client-Specific Key Derivation}

As introduced in Section V (Client Interface), client-specific keys are derived deterministically using HKDF(MRSIGNER $\|$ product\_id $\|$ master\_secret). This section formalizes the security properties of this derivation mechanism under the TEE threat model and discusses how deterministic derivation prevents inconsistent key re-issuance across enrollment/re-enrollment. The attestation process leverages well-established mechanisms for TEE identity verification \cite{menetrey2022attestation,menetrey2022tee_attestation,sfyrakis2020attestation_survey}.

\subsection{Protocol Correctness}

As illustrated in Fig. \ref{fig:udds_protocols}(a), the blind decryption protocol enables clients to obtain decryption of their sealed data without revealing the plaintext to uDDS. The protocol's correctness follows from the mathematical properties of RSA encryption and modular arithmetic.

Given ciphertext $c = m^e \bmod N$ and blinding factor $r$, the client computes blinded ciphertext $c' = c \cdot r^e \bmod N$ and sends it to uDDS. The cluster performs blind decryption $m' = c'^d \bmod N$, and the client recovers the original plaintext through unblinding: $m = m' \cdot r^{-1} \bmod N$.

\begin{theorem}[Protocol Correctness]
The uDDS blind decryption protocol correctly recovers the original plaintext $m$.
\end{theorem}

\begin{proof}
The unblinding computation yields:
\begin{align*}
m' \cdot r^{-1} &= c'^d \cdot r^{-1} \\
&= (c \cdot r^e)^d \cdot r^{-1} \\
&= c^d \cdot r^{ed} \cdot r^{-1} \\
&= m \cdot r \cdot r^{-1} = m
\end{align*}
where the third equality uses $c^d = m$ (from RSA correctness) and $r^{ed} = r$ (from $ed \equiv 1 \pmod{\phi(N)}$).
\end{proof}

The protocol provides two essential security properties inherited from established blind decryption schemes: \textit{blindness} (uDDS learns neither $c$ nor $m$, observing only the random-looking $c'$) and \textit{unforgeability} (adversaries cannot forge valid decryptions without the private key $d$).

\subsection{Implementation Aspects}

Several key implementation considerations ensure robust operation in the distributed TEE environment:

\textbf{Deterministic Key Management}: Private keys are derived deterministically from the master secret and client attestation attributes, enabling all cluster nodes to independently compute identical keys for any client while maintaining cryptographic isolation between different client applications.

\textbf{Error Handling}: Malformed SBD requests are rejected; attestation verification failures trigger immediate connection termination and audit logging. This prevents replay attacks and limits the attack surface from unauthenticated clients.

\textbf{Distributed Consistency}: The deterministic key derivation ensures that different cluster nodes produce identical blind decryption results, maintaining consistency across the distributed system without requiring explicit key synchronization.

\section{System Implementation \& Initialization}

This section describes the practical implementation aspects of uDDS, including system initialization, cluster management, and client interface design. Following the Secure Blind Decryption protocol (Section IV), this section addresses the operational aspects required for a production-ready system.

\begin{figure}[h]
    \centering
    \includegraphics[width=\columnwidth]{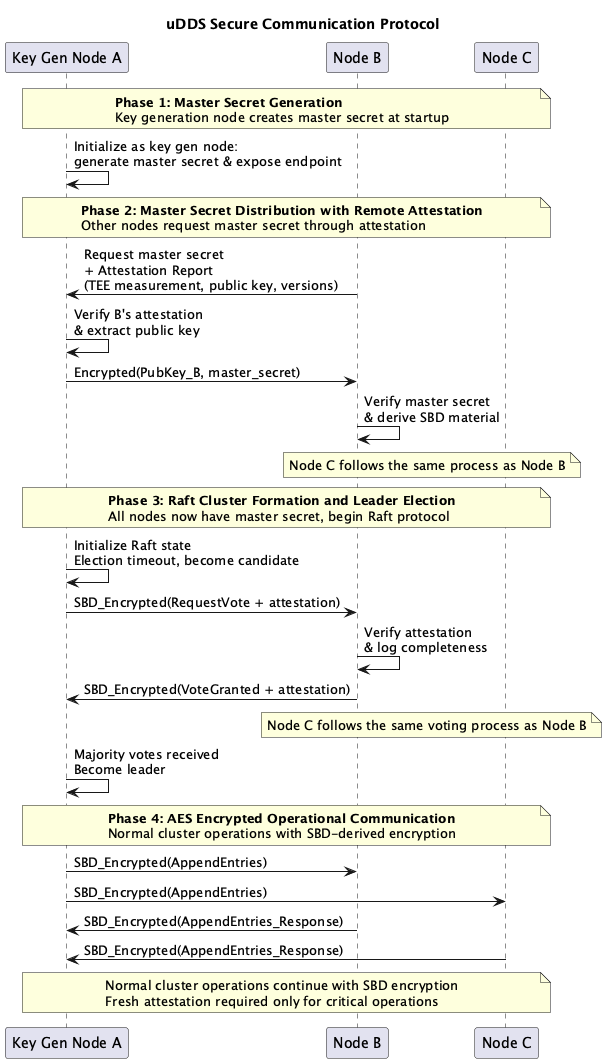}
    \caption{uDDS Secure Communication Protocol}
    \label{fig:udds_secure_comm}
\end{figure}

\subsection{System Initialization}

uDDS bootstrap follows a two-stage protocol (Fig. \ref{fig:udds_secure_comm}): \textit{secret distribution} followed by \textit{cluster formation}. A designated bootstrap node generates the master secret and derives the SBD key material within its TEE. Joining nodes perform remote attestation with the bootstrap node to prove their identity and receive the encrypted master secret. Only verified TEEs receive the secret, and all subsequent cluster communications use AES encryption derived from this shared secret.

Once a quorum possesses the master secret, nodes initiate standard Raft leader election using encrypted RequestVote and AppendEntries messages. After leader election, the cluster enters operational state where fresh attestation is required only for critical events (node admission, client enrollment).

\subsection{Cluster Membership and Audit}

Beyond initialization, uDDS manages dynamic cluster membership through consensus. When a new node joins, it submits an attestation report to the current leader; upon verification, the leader distributes the master secret and adds the node to the Raft cluster via a configuration change entry. All membership events (joins, departures, attestation failures) are logged to a TEE-protected audit trail with cryptographic signatures, enabling clients to monitor operator activity and detect unauthorized node additions. The audit log uses an LRU cache (10,000 entries) in TEE memory, balancing forensic capability with resource efficiency.

\subsection{Client Interface and Access Control}

Clients interact with uDDS through three core operations. \textit{Enrollment} requires mutual attestation: the cluster verifies the client's TEE identity (MRSIGNER, version) against a consensus-maintained version registry, rejecting downgraded clients to prevent rollback attacks. Upon verification, following the Secure Blind Decryption protocol (Section IV), the cluster derives a deterministic RSA key pair $(e, N, d)$ from client attestation attributes and provides the public key to the client.

\textit{Sealing} is client-local: the client encrypts data as $c = m^e \bmod N$ and stores it locally—uDDS never persists sealed data. \textit{Unsealing} uses blind decryption (Fig. \ref{fig:udds_protocols}(a)): the client blinds $c$ with a random factor $r$ as $\hat{c} = c \cdot r^e \bmod N$, the cluster decrypts $\hat{m} = \hat{c}^d \bmod N$, and the client unblinds to recover $m = \hat{m} \cdot r^{-1} \bmod N$. This ensures uDDS never observes plaintext or original ciphertext.

uDDS additionally provides \textit{distributed monotonic counters} (Fig. \ref{fig:udds_protocols}(b)) replicated via consensus. Clients use these for replay protection and secure versioning—counter operations require attestation and consensus commit, ensuring tamper-resistant sequence numbers that persist across client restarts and re-deployments.

\section{Security Assumptions and Threat Model}

\subsection{Trust Model}

uDDS security relies on one fundamental assumption: \textbf{clients and uDDS operators occupy separate trust domains}. The client trusts TEE hardware for attestation validity but not the uDDS operator. Critically, even an attacker who fully compromises the uDDS TEE and extracts the master secret cannot access sealed plaintext, because uDDS never observes the original ciphertext—only cryptographically blinded values. Conversely, uDDS trusts client attestation reports but not client enclaves themselves, using version registries to prevent downgrade attacks.

\subsection{Key Security Property: Resilience to TEE Compromise}

Unlike traditional TEE sealing solutions where TEE compromise immediately exposes all sealed data, uDDS provides \textbf{security even when the TEE is broken}. The blind decryption protocol ensures that uDDS nodes observe only blinded ciphertext $\hat{c} = c \cdot r^e \bmod N$, which is computationally indistinguishable from random noise. The raw encrypted data $c = m^e \bmod N$ remains exclusively on client-controlled storage and is never transmitted to uDDS.

Consider an attacker who breaks TEE isolation (e.g., via a zero-day vulnerability) and extracts the master secret, thereby obtaining the capability to derive all client private keys $(e, N, d)$. Despite possessing $d$, the attacker learns nothing about sealed data because:

\begin{enumerate}
    \item uDDS cluster nodes never stored or observed the original ciphertext $c$—only random-looking blinded values $\hat{c}$.
    \item The client stores $c$ locally; an attacker possessing only $d$ cannot decrypt data without also obtaining $c$.
    \item To decrypt sealed data, an attacker must compromise \textit{both} the uDDS TEE \textit{and} the client's local storage—a significantly higher barrier than compromising a centralized KMS.
\end{enumerate}

This separation of decryption capability (private key $d$ held by uDDS) from ciphertext storage ($c$ held by client) provides defense-in-depth: a single compromise does not expose sealed data.

\subsection{Recovery from TEE Compromise}

In the event uDDS TEE isolation is breached and the master secret is leaked, clients can perform key rotation without data loss:

\begin{enumerate}
    \item Patch the uDDS cluster to fix the TEE vulnerability 
    \item Generate a new master secret $s_{\text{new}}$. The cluster retains the old secret $s_{\text{old}}$ indefinitely to support unsealing of legacy sealed data.
    \item Clients verify the patched cluster through fresh attestation and re-enroll to obtain new key pairs $(e', N', d')$ derived from $s_{\text{new}}$.
    \item For each sealed ciphertext $c$ (encrypted with old key $e$ derived from $s_{\text{old}}$):
    \begin{itemize}
        \item Client performs blind decryption using the \textit{old} key: blinds $c$ with random $r$, server decrypts with old $d$, client unblinds to recover plaintext $m$.
        \item Client immediately re-encrypts locally with the \textit{new} public key: $c' = m^{e'} \bmod N'$.
        \item Client stores $c'$ and securely deletes $c$.
    \end{itemize}
    \item Care must be taken to ensure monotonic counters and version registry entries are properly migrated. Since these are indexed by $H = \text{HKDF}(\text{MRSIGNER} \| \text{product\_id} \| \text{master\_secret})$, the cluster temporarily maintains dual mappings by computing hashes with both $s_{\text{old}}$ and $s_{\text{new}}$. Counter lookups check both indices during the migration period, and new counter updates are written to the $s_{\text{new}}$-keyed index.
\end{enumerate}

This recovery procedure preserves confidentiality throughout: the patched server still performs blind decryption during migration and never observes plaintext $m$. The client controls plaintext only transiently during local re-encryption.

\textbf{Important}: The old master secret $s_{\text{old}}$ must be retained permanently, as clients may possess legacy sealed data that was never migrated. Discarding $s_{\text{old}}$ would render old sealed data permanently inaccessible. Recovery assumes the TEE vulnerability is \textit{patched} (verified through fresh attestation); if the attacker maintains persistent access during migration, they can extract both $s_{\text{old}}$ and $s_{\text{new}}$.

\subsection{Adversary Model}

We assume adversaries have the following capabilities:

\begin{enumerate}
    \item \textbf{Network Control}: Full control over network infrastructure (eavesdrop, modify, replay, drop messages).
    \item \textbf{TEE Compromise}: Ability to break TEE isolation through vulnerabilities (e.g., side-channel attacks, speculative execution exploits, zero-day bugs) and extract the master secret from enclave memory.
    \item \textbf{Node Compromise}: Ability to compromise individual uDDS cluster nodes (up to $\lfloor (n-1)/2 \rfloor$ nodes) and observe all cluster-internal state.
    \item \textbf{Operator Malice}: uDDS operators may actively attempt to learn sealed plaintext or tamper with operations.
\end{enumerate}

We assume adversaries \textbf{cannot}:

\begin{enumerate}
    \item \textbf{Forge Attestation Reports}: Adversaries cannot generate cryptographically valid attestation reports for unauthorized code or modified TEE binaries. This relies on hardware-rooted attestation keys protected against extraction.
    \item \textbf{Access Client Local Storage}: Adversaries cannot access the client's local storage where the original ciphertext $c$ is stored. Client-side security is the responsibility of the client's deployment environment.
    \item \textbf{Induce Byzantine Behavior}: TEE hardware prevents unauthorized code modification; compromised nodes may leak secrets (covered under TEE Compromise) or crash, but cannot execute arbitrary malicious logic. This justifies CFT (Raft) over BFT \cite{zhang2021tee_bft}.
\end{enumerate}

\subsection{Security Guarantees}

Under these assumptions, uDDS provides:

\begin{enumerate}
    \item \textbf{Operator-Oblivious Unsealing}: uDDS operators learn neither plaintext $m$ nor original ciphertext $c$, even with complete access to cluster internals.
    \item \textbf{TEE-Compromise Resilience}: Compromise of the uDDS TEE and extraction of the master secret does not expose sealed data, as attackers observe only useless blinded values $\hat{c}$ and lack access to client-stored ciphertext $c$.
    \item \textbf{Separation of Concerns}: Decryption capability (private key $d$) is separated from ciphertext storage ($c$). An attacker must compromise both uDDS and client systems to decrypt sealed data.
    \item \textbf{Post-Compromise Recovery}: Clients can rotate keys and re-seal data after TEE compromise without data loss, operator trust, or plaintext exposure during migration.
    \item \textbf{Rollback Resistance}: Consensus-replicated version registries and monotonic counters prevent downgrade and replay attacks.
    \item \textbf{Crash Fault Tolerance}: The cluster tolerates up to $\lfloor (n-1)/2 \rfloor$ node failures while maintaining availability.
\end{enumerate}

\subsection{Out-of-Scope Threats}

The following scenarios are outside our threat model:

\begin{enumerate}
    \item \textbf{Attestation Forgery}: If adversaries can forge attestation reports (e.g., through hardware supply-chain attacks on attestation signing keys), they can impersonate legitimate clients or nodes. All security guarantees depend on attestation integrity.
    \item \textbf{Dual Compromise (TEE + Client)}: If an adversary compromises both the uDDS TEE (obtaining $d$) and the client's local storage (obtaining $c$), they can decrypt sealed data offline. This is inherent to any sealing system where decryption keys exist.
    \item \textbf{Denial of Service}: An adversary controlling $\lceil n/2 \rceil$ nodes can halt consensus and deny service, but cannot learn sealed data.
\end{enumerate}

\section{Evaluation}

We evaluate uDDS on a 9-node AWS Nitro Enclave cluster (c7i.xlarge instances, 4 vCPUs, 8GB RAM per node) deployed across 5 AWS regions: 2 nodes in ap-southeast-1, 2 in ap-northeast-1, 2 in ap-northeast-2, 2 in us-east-1, and 1 in us-east-2. This multi-region deployment evaluates both performance and geographic fault tolerance. Our implementation uses Go 1.21 with the Hashicorp Raft library, RSA-4096 for blind decryption, and AES-256-GCM for intra-cluster encryption. While our current prototype targets Nitro Enclaves as the uDDS client, the design supports SGX and TrustZone through platform-specific attestation adapters with no changes to client-facing APIs or core blind decryption protocols.

\subsection{Initialization Performance}

Table \ref{tab:init_perf} shows cluster bootstrap latency. Master secret generation timing measures the generator node's complete initialization: from process start through enclave setup, secret generation (32 random bytes), and HTTP endpoint registration until ready to serve distribution requests, completing in 2045ms. The generator node starts first, then all 8 follower nodes launch simultaneously and request the master secret in parallel. Secret distribution latency varies per node (643--2733ms, average 1619ms) due to inter-region network variability and attestation overhead; the slowest node (2733ms) determines when secret distribution completes. Raft leader election begins after all nodes possess the master secret, completing in 3131ms dominated by cross-region consensus rounds. Total bootstrap time is 7.9 seconds (master generation node ready + max secret distribution + leader election). 

\begin{table}[h]
\centering
\caption{Cluster Initialization Latency (9 nodes, 5 regions)}
\label{tab:init_perf}
\begin{tabular}{|l|r|}
\hline
\textbf{Operation} & \textbf{Latency (ms)} \\
\hline
Master gen node ready (start to endpoint) & 2045 \\
Secret distribution (parallel, 8 nodes) & \\
\quad Average per node & 1619 \\
\quad Range (min--max) & 643--2733 \\
\quad Completion (bottleneck node) & 2733 \\
Raft leader election & 3131 \\
\hline
\textbf{Total cluster bootstrap} & \textbf{7909} \\
\hline
\end{tabular}
\end{table}

\subsection{Operational Throughput}

We measure three key operations across 1000 requests each: blind decryption (unsealing), monotonic counter increments, and client enrollment. Results appear in Table \ref{tab:ops_perf}.

\begin{figure}[h]
    \centering
    \includegraphics[width=\columnwidth]{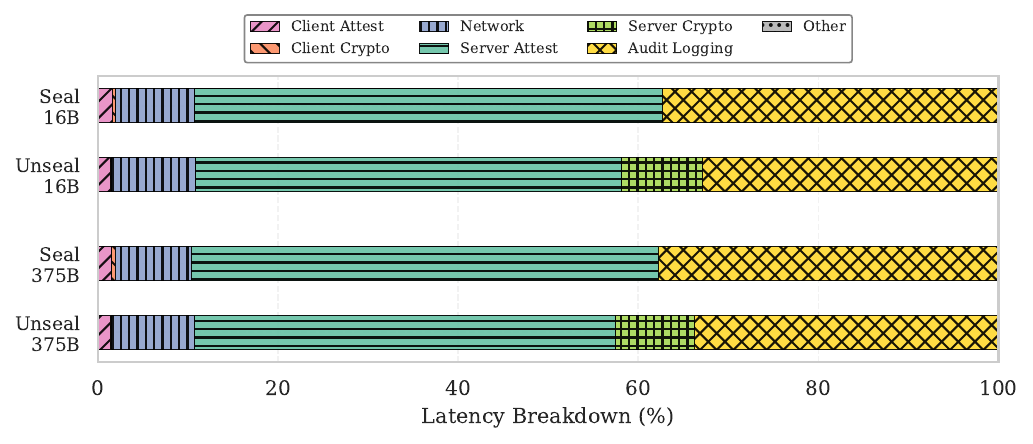}
    \caption{End-to-end latency breakdown for seal and unseal operations showing client-side, network, and server-side components. Attestation verification (47--52\%) and audit logging (43--48\%) are primary contributors, while RSA-4096 blind decryption contributes only 8\% for unseal operations.}
    \label{fig:latency_breakdown}
\end{figure}

\textbf{Seal/Unseal Operations}: Table \ref{tab:seal_unseal_perf} and Figure \ref{fig:latency_breakdown} present detailed performance across payload sizes based on 1000 requests per configuration. Sealing averages 288--294ms and unsealing 314--315ms, with minimal variance ($<$2\%) across 16--375 byte payloads. The breakdown reveals attestation verification (47--52\%) and consensus logging (43--48\%) as primary contributors, while RSA-4096 blind decryption contributes only 24--25ms (8--9\%).

\begin{table}[h]
\centering
\caption{Seal/Unseal Performance}
\label{tab:seal_unseal_perf}
\begin{tabular}{|l|c|c|c|c|}
\hline
\textbf{Operation} & \textbf{Payload} & \textbf{Avg (ms)} & \textbf{p99 (ms)} & \textbf{Throughput} \\
\hline
Seal & 16B & 288 & 394 & 3.48/sec \\
Seal & 375B & 294 & 361 & 3.40/sec \\
\hline
Unseal & 16B & 315 & 645 & 3.17/sec \\
Unseal & 375B & 314 & 600 & 3.19/sec \\
\hline
\end{tabular}
\end{table}

\textbf{Monotonic Counters}: Increment operations require consensus and average 286ms (p95: 328ms, p99: 351ms). The operation decomposes into attestation verification (138ms, 48\%) and Raft consensus across 5 regions (123ms, 43\%), with minimal processing overhead ($<$1ms). Counter throughput is 3.5 ops/sec, bottlenecked by cross-region consensus serialization.

\textbf{Client Enrollment}: First-time attestation and key derivation complete in approximately 410ms, including attestation verification (130--137ms) and consensus commit to update the version registry. The enrollment process also provisions audit log entries, contributing to overall latency. Subsequent operations use cached sessions, eliminating attestation overhead.

\begin{table}[h]
\centering
\caption{Additional Operational Performance}
\label{tab:ops_perf}
\begin{tabular}{|l|r|r|r|}
\hline
\textbf{Operation} & \textbf{Avg (ms)} & \textbf{p99 (ms)} & \textbf{Throughput} \\
\hline
Counter increment & 286 & 351 & 3.5/sec \\
Client enrollment & 410 & 512 & 2.4/sec \\
\hline
\end{tabular}
\end{table}

\subsection{Fault Tolerance \& Recovery}

We evaluated cluster resilience by simulating leader failure during steady-state operation to validate uDDS crash-fault tolerance claims.

\textbf{Test Setup}: 9-node Nitro cluster (1 leader, 8 followers) across 5 AWS regions (Singapore, Tokyo, Seoul, Virginia, Ohio) running concurrent counter operations at 3.5 ops/sec. During operation, we killed the leader process without warning to simulate node failure.

\textbf{Results}:
\begin{itemize}
    \item \textit{Total Recovery Time}: 2.9 seconds from leader failure to new leader ready
    \item \textit{Data Loss}: Zero—all completed operations replicated to quorum before failure
    \item \textit{In-flight Requests}: 10 counter requests timed out during the 2.9-second recovery window; clients received errors and retries after recovery succeeded without duplication
\end{itemize}

\subsection{Cluster Scalability}

We measured how latency scales with cluster size to understand operational limits and the trade-offs between geographic fault tolerance and performance.

\textbf{Test Setup}: Raft clusters of varying sizes (3, 5, 7, 9 nodes) deployed across multiple AWS regions. For each configuration, a client sent 1000 unsealing requests with 375-byte payloads; we measured average and tail (99th percentile) latency, as well as leader re-election time after simulated leader failure.

\textbf{Results}:

\begin{table}[h]
\centering
\caption{Scalability with Cluster Size}
\label{tab:scalability}
\small
\begin{tabular}{|c|c|c|c|c|}
\hline
\textbf{Size} & \textbf{Seal} & \textbf{Unseal} & \textbf{Counter} & \textbf{Re-elect} \\
\hline
3n (2r) & 72 (116) & 97 (141) & 63 (108) & 1180 \\
\hline
5n (3r) & 212 (221) & 236 (245) & 198 (209) & 2233 \\
\hline
7n (3r) & 204 (213) & 227 (237) & 200 (212) & 2418 \\
\hline
9n (5r) & 294 (361) & 314 (600) & 286 (351) & 2931 \\
\hline
\end{tabular}

\vspace{2pt}
\scriptsize Note: All values show in milliseconds
\end{table}

\textbf{Observation}: All operations (sealing, unsealing, and counter increments) exhibit growth with cluster size and geographic distribution. The 3-node, 2-region deployment (Singapore + Tokyo) achieves the best performance. Counter operations perform best due to their simpler workflow—requiring only attestation and consensus without cryptographic operations.

\section{Conclusion}

This paper presents uDDS (Universal Distributed Data Sealing), a novel solution that addresses the critical limitations of existing TEE data sealing mechanisms. By providing a unified sealing interface that works identically across SGX, TrustZone, and Nitro platforms, uDDS eliminates platform-specific code duplication and the need for developers to master multiple sealing APIs.

Our key contributions include: (1) a blind decryption protocol that maintains data confidentiality even from the sealing service operator, enabling third-party operation without trust compromise; (2) a Raft-based distributed architecture that replicates cryptographic secrets exclusively in TEE memory, achieving crash fault tolerance without persistent storage; (3) a universal interface supporting sealing, unsealing, and monotonic counters across heterogeneous TEE platforms; and (4) empirical validation demonstrating practical performance with 315ms unsealing latency in multi-region deployment.

Our prototype implementation validates the practical viability of this design. The evaluation demonstrates that running the complete Raft consensus protocol within AWS Nitro Enclaves is not only feasible but scales effectively to at least 9 nodes across multiple geographic regions. Notably, the uDDS architecture achieves resilience without requiring the server to perform any data sealing operations itself—instead, fault tolerance emerges naturally from the distributed redundancy inherent in the Raft protocol. The measured performance confirms practicality: an overall latency of approximately 320ms for both unseal and counter operations represents acceptable overhead for highly secure cryptographic operations that provide distributed consensus, remote attestation, and geographic redundancy.

While uDDS provides practical universal sealing, several trade-offs warrant consideration. The distributed architecture introduces higher latency (320ms) compared to platform-native sealing ($<$5ms for local SGX sealing), making uDDS most suitable for applications prioritizing security, portability, and fault tolerance over ultra-low latency. The current prototype targets only AWS Nitro Enclaves, though the architecture supports SGX and TrustZone through platform-specific attestation adapters. Applications with no cross-platform requirements or those requiring sub-100ms response times may prefer optimized single-platform deployments.

Future work includes completing SGX and TrustZone implementations, optimizing counter throughput through request batching, and integrating with confidential computing frameworks such as MarbleRun and Gramine to improve developer adoption. Multi-Raft architectures with regional sharding could further reduce latency by localizing most operations within a geographic region while maintaining cross-region fault tolerance.

\bibliographystyle{IEEEtran}
\bibliography{mybibliography}


\appendix
\section{Multi-Region Raft Consensus Availability}
\label{app:raft-availability}

\subsection{Data Sources and Regional Availability}

We derive the per-region failure probability from three comparable independent sources:

\begin{table}[h]
\centering
\caption{AWS Regional Availability Data Sources}
\label{tab:data-sources}
\begin{tabular}{|l|l|l|l|}
\hline
\textbf{Source} & \textbf{Metric} & \textbf{Value} & \textbf{Reference} \\
\hline
AWS SLA & Multi-AZ Uptime & 99.99\% & \cite{AWS_SLA_2022} \\
\hline
AWS SLA & Single Instance Uptime & 99.5\% & \cite{AWS_SLA_2022} \\
\hline
Frost \& Sullivan & APAC Uptime & 99.54\% & \cite{FrostSullivan_2024} \\
\hline
Uptime Institute & Cloud Regions Study & 75\% outages & \cite{UptimeInstitute_2024} \\
\hline
\end{tabular}
\end{table}

\subsection{Primary Data Source Selection}

These three sources are comparable and all indicate similar regional failure rates. AWS's 99.5\% SLA for single instances~\cite{AWS_SLA_2022} translates to a 0.5\% annual failure rate. Frost \& Sullivan's empirical measurement of AWS APAC infrastructure observed 99.54\% uptime~\cite{FrostSullivan_2024}, equivalent to 0.46\% annual failure. The Uptime Institute's 2024 study found that 75\% of 116 cloud provider regions experienced at least one outage~\cite{UptimeInstitute_2024}. This is consistent with 99.5\% availability: given 43.8 hours of annual downtime and assuming typical outage durations of 2--4 hours (supported by historical AWS incidents~\cite{ThousandEyes_2025}), regions experience multiple distributed incidents annually, making it likely that most regions encounter at least one outage per year.

We select AWS's Single Instance SLA of 99.5\% (0.5\% failure rate) as our primary estimate because:

\begin{enumerate}
    \item It is a contractual commitment directly from AWS, with no regional specificity that might skew results.
    \item It is slightly more conservative than Frost \& Sullivan's observed 99.54\%, providing a safety margin.
    \item It aligns with industry-wide observations from Uptime Institute.
    \item We deploy one node per region (not multi-AZ within a region), so the single-instance SLA is the applicable baseline.
\end{enumerate}

This yields:

\begin{equation}
    p_{\text{region}} = 1 - 0.995 = 0.005 \text{ (per-region annual failure probability)}
\end{equation}

\subsection{Raft Quorum Availability}

For a 9-node Raft cluster deployed across 9 different AWS regions with quorum requirement $q = 5$, assuming independent regional failures justified by AWS's regional isolation architecture~\cite{AWS_FaultIsolation_2024}:

\begin{equation}
    P(\text{Quorum Maintained}) = \sum_{k=0}^{4} \binom{9}{k} p^k (1-p)^{9-k}
\end{equation}

With $p = 0.005$:

\begin{equation}
    P(\text{Quorum Lost}) = 3.87 \times 10^{-10} \text{ per year}
\end{equation}

The resulting system availability is:

\begin{equation}
    \boxed{A_{\text{uDDS}} = 99.9999999613\%}
\end{equation}

The mean time between quorum failures is:

\begin{equation}
    \boxed{\text{MTBF} \approx 2.58 \text{ billion years}}
\end{equation}

\end{document}